\documentclass[11pt]{article}
\usepackage[utf8]{inputenc}
\usepackage[T1]{fontenc}
\usepackage[margin=1in]{geometry}
\usepackage{graphicx}
\usepackage{amsmath,amssymb,amsthm,amsfonts}
\usepackage{mathrsfs}
\usepackage{dsfont}
\usepackage{enumitem}
\usepackage{xcolor}
\usepackage[colorlinks=true,linkcolor=blue!60!black,citecolor=blue!60!black,urlcolor=blue!60!black]{hyperref}
\usepackage{cleveref}
\crefname{equation}{eq.}{eqs.}
\Crefname{equation}{Eq.}{Eqs.}
\crefname{section}{section}{sections}
\Crefname{section}{Section}{Sections}
\crefname{appendix}{appendix}{appendices}
\Crefname{appendix}{Appendix}{Appendices}
\crefname{figure}{fig.}{figs.}
\Crefname{figure}{Fig.}{Figs.}
\crefname{theorem}{theorem}{theorems}
\Crefname{theorem}{Theorem}{Theorems}
\crefname{remark}{remark}{remarks}
\crefname{enumi}{property}{properties}
\Crefname{enumi}{Property}{Properties}

\newcommand{\dd}{\mathop{\mathrm{d}\!}{}}
\newcommand{\deriv}[2]{\dfrac{\dd #1}{\dd #2}}

\newcommand{\Res}{\mathop{\mathrm{Res}}}
\newcommand{\Disc}{\mathop{\mathrm{Disc}}}

\newcommand{\eqdef}{\stackrel{\text{def}}{=}}

\theoremstyle{remark}

\usepackage[normalem]{ulem}

\newcommand{\add}{\bgroup\markoverwith{\textcolor{cyan!35}{\rule[-0.6ex]{2pt}{2.5ex}}}\ULon}

\title{On the Complex Origin of Love}

\author{Bruno Bucciotti\thanks{\texttt{bbucciot@asu.edu}} \quad and \quad Maulik Parikh\thanks{\texttt{maulik.parikh@asu.edu}}\\[2mm]
\normalsize Department of Physics and Beyond: Center for Fundamental Concepts in Science,\\
\normalsize Arizona State University, Tempe, AZ 85287, USA}

\date{}

\begin{document}

\maketitle

\thispagestyle{empty}

\begin{abstract}
\noindent
We study linear static Love numbers of Schwarzschild black holes, both for a scalar field and for gravity. By complexifying the radial coordinate, we show that whether the Love numbers vanish at linear order is essentially dictated by whether the solution at infinity has a branch cut.
This insight immediately yields the vanishing of the Love numbers for all $\ell$ in four dimensions and for the known $\ell$ in higher dimensions, without the need for explicit solutions.
\end{abstract}
\vspace*{\fill}

\newpage

\section{Introduction}
\label{sec:intro}
A compact object is deformed in the presence of the perturbing gravitational field of an external source. For weak static perturbations, the multipole moments of the deformation are proportional, at linear order, to those of the perturbing field; the constants of proportionality are known as the tidal Love numbers~\cite{Flanagan:2007ix,Hinderer:2007mb,Damour:2009vw,Binnington:2009bb}.
Famously, the static tidal Love numbers of four-dimensional black holes in Einstein gravity vanish~\cite{Damour:2009vw,Binnington:2009bb,Kol:2011vg,Hui:2020xxx,Chia:2020yla,Charalambous:2021mea,LeTiec:2020spy}, in striking contrast to those of a neutron star with the same external geometry. This tantalizing property of black holes has by now several derivations, from analysis of explicit solutions of the linearized Einstein equations to hidden symmetries of the static sector~\cite{Hui:2021vcv,Charalambous:2021mea,Combaluzier-Szteinsznaider:2024sgb,Sharma_2024}, and it has been extended to quadratic order in the tidal amplitude, for both parities~\cite{Riva:2023rcm,Iteanu:2024dvx}, and to all orders for static, axisymmetric, parity-even tidal fields~\cite{Gurlebeck:2015xpa,Combaluzier-Szteinsznaider:2024sgb,Kehagias:2024rtz,Gounis:2024hcm}, while a symmetry argument covering both parities was proposed in~\cite{Parra-Martinez:2025bcu}. At cubic order, however, non-axisymmetric tides can induce nonzero Love numbers~\cite{Bucciotti:2026ydb,Zhang:2026uuv,Parra-Martinez:2026uul}.
We refer the reader to~\cite{Rodriguez:2026iot,Chakraborty:2026qru} for reviews.

In this paper, we approach the vanishing of black hole Love numbers using the techniques of complex analysis. The method is powerful and simple, and notably does not require any explicit solutions of the perturbation equations, with the only input being regularity at the horizon. Here is how it works. Consider, for simplicity, a minimally-coupled free massless scalar field, $\Phi$, on the background of a Schwarzschild black hole of radius $r_H$. In the usual Schwarzschild coordinates, each static multipole mode $\phi_{\ell} (r)$ obeys an ordinary linear differential equation in the radial coordinate $r$. Far from the black hole, the leading terms of the solution (in $D = 4$) are a combination of $r^\ell$ and $r^{-\ell-1}$, the coefficient of the latter being proportional to the tidal Love number. The simple observation on which this paper rests is that the coefficient of the $r^{-\ell-1}$ term can be extracted as the residue of $r^\ell \phi_{\ell}$ computed on a contour integral along a large circle in the complex $r$ plane. This invites us to extend our differential equation, which started life restricted to the region $r > r_H$, to the entire complex plane. Having done so, the vanishing of black hole Love numbers is then mapped to the problem of asking whether the contour integral vanishes. This follows from Cauchy's integral theorem so long as the solution is analytic everywhere inside the contour. To determine that, we examine the differential equation for $\phi_{\ell}$ again. That equation  has (in the terminology of Frobenius) three regular singular points: at the origin of the complex $r$ plane, at the horizon, and at infinity. In particular, one sees that, while the solution near the complex origin has no poles, it could potentially have a logarithmic term. If such a term were present, it would spoil the assumption of analyticity in Cauchy's theorem. The problem now boils down to showing that there is no logarithmic term at the origin.

Next we note that, if there is indeed a logarithm near the origin, then there must be a branch cut, and that this branch cut must necessarily terminate at one of the other regular singular points. Now we invoke regularity at the horizon: a branch cut cannot end there. Thus any branch cut from the origin can only end at the point at infinity. The last step is to show the absence of a logarithm (more generally, of non-analyticity) at infinity; this is not automatic since analysis of the differential equation shows that the two Frobenius exponents at infinity differ by an integer. At linear order we prove that no such logarithm can arise, using only the fact that the exponents at the three singular points are integers. In the absence of a logarithm at infinity, the solution must be single valued there. By regularity, it is analytic at the horizon. These two facts together prohibit the existence of a logarithmic term at the origin: the branch cut emerging from a putative branch point at $r = 0$ would have no other branch point to end on. 
This completes the proof: the solution is analytic, the contour integral vanishes by Cauchy's theorem, and hence so does the tidal Love number.

This derivation is straightforward and parsimonious in its assumptions. It has the flavor of several other results for black holes, in which the assumption of regularity at the horizon dictates calculations at infinity. There was no need to match near-horizon solutions to asymptotic solutions, or even to find solutions at all. In our approach, it is Cauchy's theorem that links the large distance behavior to the solution inside. Moreover, by multiplying the solution by an arbitrary power of $r$ (not just $r^\ell$) before integrating, the same argument shows that every coefficient of the large distance expansion beyond a finite polynomial vanishes: the regular tidal field is a polynomial in $r$.

The structure of the paper is as follows. In \cref{sec:linear}, we present the derivation in detail for a free, massless scalar field on the background of a four-dimensional Schwarzschild black hole: we apply the Frobenius method, prove the absence of logarithms at infinity, and present the contour argument, to conclude that all tidal Love numbers vanish. We then contrast the corresponding situation for a neutron star, which lacks the regularity assumption. In the remainder of the paper, we present some extensions. In \cref{sec:extensions}, we generalize the derivation to $D$ dimensions. In higher dimensions, the only Love numbers that necessarily vanish are those for which $\frac{\ell}{D-3}$ is an integer. We show that this property easily follows from our complex contour method. We also extend the derivation to Reissner-Nordstr\"om black holes, for which the singular point at the origin turns out to be replaced by one at the Cauchy horizon. 
In \cref{sec:gravity} we turn to gravitational perturbations of the Schwarzschild geometry, and we map the problem onto the scalar one. In \cref{sec:sources} we go beyond linear order, where the lower orders act as a source. We state the assumptions under which the argument extends, and we discuss what happens when they fail, e.g. when the source generates a logarithm at infinity, as for the cubic gravitational Love numbers, or has a pole at the origin.
Finally, \cref{sec:conclusions} contains some concluding remarks.

\section{Free scalar field}
\label{sec:linear}

Let us illustrate the idea with the simplest example, namely a minimally-coupled massless free scalar field, $\Phi$, on the background of a four-dimensional Schwarzschild black hole. When the scalar is time-independent, it obeys Laplace's equation; 
static gravitational perturbations can be mapped to the same equation. Separating variables,
$\Phi= \sum \phi_\ell (r)Y_{\ell m}(\theta,\varphi)$, we see that $\phi_\ell$ obeys an ordinary differential equation in the radial coordinate
\begin{equation}
\label{eq:scalar_eq}
    \frac{1}{r^2}\deriv{}{r}\left(r^2f(r)\,\phi_\ell'(r)\right)-\frac{\ell(\ell+1)}{r^2}\phi_\ell(r)=0\,,\qquad f=1-\frac{r_H}{r}\,,
\end{equation}
which we write in the standard form
\begin{equation}
\label{eq:general_ODE}
    \phi_\ell''+p(r)\,\phi_\ell'+q(r)\,\phi_\ell=0\,,\qquad p=\frac{2}{r} + \frac{f'}{f} = \frac{2r-r_H}{r(r-r_H)}\,,\qquad q=-\frac{\ell(\ell+1)}{r^2 f} = -\frac{\ell(\ell+1)}{r(r-r_H)}\,.
\end{equation}
Here $r_H$ is the radius of the black hole event horizon.
Both $p$ and $q$ are rational functions, so \cref{eq:general_ODE} makes sense for complex $r$, and its solutions are analytic wherever $p$ and $q$ are. Note that $p$ and $q$ have poles at $r = 0$ and $r = r_H$.

It is worth pausing to mention what the point $r=0$ is. \Cref{eq:scalar_eq} is the equation for the exterior of the black hole, $r>r_H$. Its continuation to complex $r$ is a purely mathematical operation, and the singularity it meets at $r=0$ is a singularity of the coefficients, not the curvature singularity of the Schwarzschild interior, where no static geometry exists. But, curiously, it turns out that if we had written the Laplace equation in Painlev\'e coordinates (which are valid for $r > 0$, not just $r > r_H$), we would have obtained \cref{eq:scalar_eq}, only now $r = 0$ would have corresponded to the geometric singularity! We comment more on this below.

\subsection{Form of solutions}
\label{sec:form_of_solutions}

The existence of singular coefficients requires us to use the method of Frobenius (reviewed in \cref{app:frobenius}). Both $r=0$ and $r=r_H$ are regular singular points, with Frobenius exponents $\{s_1, s_2\}$
\begin{equation}
\label{eq:exponents_scalar}
    r=0:\ \{0,0\}\,,\qquad r=r_H:\ \{0,0\}
    \, .
\end{equation}

Since we have repeated, vanishing Frobenius exponents, by properties 1 and 4 (see \cref{app:frobenius}), the local solutions near the origin and the horizon must take the form
\begin{equation}
\label{eq:local_solution_origin}
\phi_\ell (r \approx 0) = a_\ell^0 \, A(r) + b_\ell^0 \left[ B(r) + A(r) \ln r \right] \, ,
\end{equation}
\begin{equation}
\label{eq:local_solution_horizon}
\phi_\ell (r \approx r_H) = a_\ell^{r_H} \, C(r) + b_\ell^{r_H} \left[ D(r) + C(r) \ln (r-r_H) \right] \, ,
\end{equation}
where $A(r)$ and $B(r)$ are analytic in a neighborhood of $r=0$, and $C(r)$ and $D(r)$ are analytic in a neighborhood of $r=r_H$. We normalize them to $A(0)=C(r_H)=1$ and $B(0)=D(r_H)=0$, while the coefficients $a_\ell$ and $b_\ell$ are arbitrary constants. Note that since the Frobenius exponents are zero at both the origin and the horizon, there are no poles there: all the non-analyticity comes from the logarithms. In particular, a solution regular at the horizon must be analytic there, forcing $b_\ell^{r_H}$ to be zero. \Cref{eq:scalar_eq} is invariant under $r\to r_H-r$, which exchanges the origin with the horizon, so the local solutions at the two points are mapped into each other. However, this does not immediately relate the behavior of a given solution at the origin to its behavior at the horizon.
We can also examine the behavior at infinity, by changing variables to $u=1/r$:
\begin{equation}
\label{eq:ODE_at_infinity}
    \frac{d^2}{du^2} \phi_\ell - \frac{r_H}{1-r_H u}\frac{d}{du} \phi_\ell - \frac{\ell(\ell+1)}{u^2(1-r_H u)} \phi_\ell = 0
\end{equation}
from which we see that the point at infinity ($r = \infty, u = 0$) is also a regular singular point with Frobenius exponents:
\begin{equation}
\label{eq:exponent_at_infinity}
   r=\infty:\ \{\ell+1,\,-\ell\}\quad(\text{in the variable }u = 1/r)\,.
\end{equation}
Here the two Frobenius exponents differ by an integer, which is a special case. At infinity, the most general solution is
\begin{equation}
\label{eq:local_solution_infinity}
\phi_\ell (u \approx 0) = a_\ell^\infty \, u^{\ell+1} F(u) + b_\ell^\infty \left[ u^{-\ell} H(u) + c \, u^{\ell+1} F(u) \ln u \right] \, ,
\end{equation}
where $F(u)$ and $H(u)$ are analytic in a neighborhood of $u=0$ and normalized to $F(0)=H(0)=1$, while $a_\ell^\infty$ and $b_\ell^\infty$ are arbitrary constants. The logarithm is allowed because of \cref{prop:int}. Contrary to \cref{eq:local_solution_origin,eq:local_solution_horizon}, where its coefficient can be normalized to one, here the normalization is fixed by the leading term $u^{-\ell}$, so the coefficient $c$ is determined by the equation and it may vanish or not. Rewriting \cref{eq:local_solution_infinity} in terms of $r$, the two independent solutions  are
\begin{equation}
\label{eq:nolog_infinity}
    \phi_{\rm response}=\frac{1}{r^{\ell+1}}\left[1+\mathcal{O}\left(\frac{r_H}{r} \right)\right] \, ,\qquad
    \phi_{\rm tidal}=r^{\ell}\left[1+\mathcal{O}\left(\frac{r_H}{r} \right)\right]-c\,\phi_{\rm response}\ln r \, .
\end{equation}
These two functions are a basis of solutions \footnote{The logarithm contains an arbitrary scale $\mu$, which we leave implicit. If $c\neq0$, changing $\mu$ shifts $\phi_{\rm tidal}$ by a multiple of $\phi_{\rm response}$. We comment further on the role of $\mu$ in \cref{sec:laurent}.} adapted to the point at infinity, and their definition does not involve the behavior at the horizon or at the origin. The solution $\phi_{\rm response}$ decays at infinity, where it does not have a branch point (\cref{prop:larger}) and is thus single valued there. The solution $\phi_{\rm tidal}$ grows at infinity, and we have the freedom (property 3) to define it to not include a term $r^{-\ell-1}$.

We will now prove
that $c=0$ and the logarithmic singularity at infinity is actually absent from $\phi_{\rm tidal}$.
Remarkably, this will suffice to show that black hole tidal Love numbers vanish for linear perturbations.

\subsection{Absence of logarithms at infinity}
\label{sec:no_log_linear}
\begin{figure}
    \centering
    \includegraphics{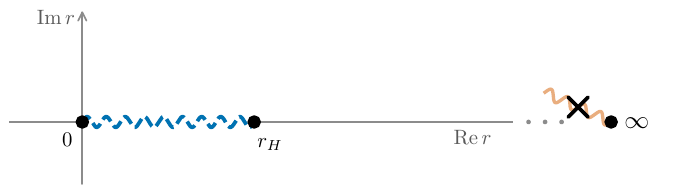}
    \caption{The complex $r$ plane, with the three singular points $0$, $r_H$ and infinity (black dots, with the point at infinity drawn schematically on the right). The dashed wavy blue line is the branch cut between $0$ and $r_H$. It exists only for the decaying solution, while the solution regular at the horizon does not have it. The crossed out orange line indicates that no branch cut starts at infinity. The solution regular at the horizon is then analytic in the whole finite plane.}
    \label{fig:complex_plane}
\end{figure}

First, we show that $\phi_{\rm response}$ must have a logarithmic branch cut between $r_H$ and $0$. To see this, note that $\phi_{\rm response}$ vanishes at infinity. Moreover, as seen in \cref{eq:nolog_infinity}, it is analytic in the region $r_H < |r| < \infty$. If, however, it were analytic in the whole complex plane then, by Liouville's theorem, it would have to be identically zero.
Hence we conclude that $\phi_{\rm response}$ must not be analytic in the region $|r| \leq r_H$. Since we already know from our Frobenius analysis that there are no poles, the only possibility is that it must have a branch cut. A cut must join two singular points (\cref{prop:cut}), and it cannot reach infinity, where $\phi_{\rm response}$ is single valued. It therefore joins $0$ and $r_H$, 
as indicated by the blue line in \cref{fig:complex_plane}. 

Now, the generic field is a linear combination, $\phi_{\ell} = a_\ell^\infty \phi_{\rm response} + b_\ell^\infty \phi_{\rm tidal}$. We would like to consider the linear combination of these that is regular at the horizon, which must have nonzero $b_l^\infty$ since $\phi_{\rm response}$ by itself is singular. Let us therefore write this as $\phi_{\rm regular} = b_l^\infty (\phi_{\rm tidal} + \lambda \phi_{\rm response})$. In fact, since we are interested in the Love numbers (which are ratios), we can drop the overall coefficient. With that normalization, $\lambda$ is just the tidal Love number, and we can write:
\begin{equation}
\label{eq:phi_regular}
    \phi_{\rm regular}=\phi_{\rm tidal}+k_\ell\,\phi_{\rm response} \, .
\end{equation}
The first term is the external tidal field, which we can think of as being produced by a distant source. The second term decays away from the black hole, and it is the response to the tidal field. Its coefficient $k_\ell$ is the Love number.

Consider now $\phi_{\rm regular}$, which by construction is regular at the horizon. 
If it has a branch cut, this must connect $r=0$ and $r=\infty$, and we place it along the negative real axis. The values of $\phi_{\rm regular}$ on the two sides of the cut solve the same linear homogeneous equation, so their difference $\delta\phi$ is also a solution, and it is the same solution along the whole cut. We can identify it from either end, using that $\ln r$ changes by $2\pi i$ (\cref{prop:monodromy}). Close to infinity, \cref{eq:nolog_infinity} shows that the change must be proportional to the response. Close to $r=0$ we have $\phi_{\rm regular}=\alpha\,\phi_0+\beta\,\tilde\phi_0$, where $\phi_0$ is the solution analytic at $r=0$ and $\tilde\phi_0=\phi_0\ln r+(\text{analytic})$, so the change must be proportional to the regular solution. Equating the two we find
\begin{equation}
\label{eq:nolog_match}
    \delta\phi=-2\pi i\,c\,\phi_{\rm response}=2\pi i\,\beta\,\phi_0 \, .
\end{equation}
If $c\neq0$, then $\phi_{\rm response}$ is regular at $r=0$, in contradiction with the previous paragraph. We conclude that $c=0$ and there is no logarithm at infinity. It also follows that $\beta=0$, so $\phi_{\rm regular}$ is analytic in the whole complex plane and grows like $r^\ell$.

\subsection{The Love number as a residue}
\label{sec:residue}
Since we are after the coefficient of $r^{-\ell-1}$ in the regular solution, we consider the integral 
\begin{equation}
\label{eq:Love_integral}
    k_\ell=\frac{1}{2\pi i}\oint_{|r|=R}r^\ell\,\phi_{\rm regular}(r)\,\dd r
\end{equation}
along a circle of large radius $R$, with $\phi_{\rm regular}=\phi_{\rm tidal}+k_\ell\,\phi_{\rm response}$ as in \cref{eq:phi_regular}. The integral picks out $k_\ell$ because $\phi_{\rm response}$ contributes only through its leading term $r^{-\ell-1}$, whereas $\phi_{\rm tidal}$ contributes nothing.

Recalling that branch cuts must join two singular points, not having cuts starting at $r_H$ or at infinity, as proved in the previous section, implies there cannot be one starting at the origin. This is the case for $\phi_{\rm regular}$, where the contour can then be shrunk to zero without encountering any singularity, and
\begin{equation}
    k_\ell=0\,.
\end{equation}
This shows that the Love number vanishes. In fact, substituting $r^\ell$ with $r^n$, $n\ge 0$, the same argument shows that the solution is a polynomial in $r$. Notice that we never needed to match a near-horizon solution to a far away one.

\subsection{Remark on Painlev\'e coordinates}
Since the Schwarzschild coordinate time $t$ breaks down at the horizon, we can switch to Painlev\'e time $t_p$, which can be regarded as the proper time of observers falling radially from rest at infinity,
\begin{equation}
\label{eq:painleve}
    t_p=t+a(r)\,,\qquad a'(r)=\frac1f\sqrt{\frac{r_H}{r}}\,,\qquad \dd s^2=-f\,\dd t_p^2+2\sqrt{\frac{r_H}{r}}\,\dd t_p\,\dd r+\dd r^2+r^2\dd\Omega^2\,.
\end{equation}
This metric is regular at the future horizon and covers all $r>0$. 
The square roots, which would introduce additional branch cuts in the complex $r$ plane, enter the wave equation only through terms containing $\partial_{t_p}$ and thus drop out for stationary fields, for which $\partial_t=\partial_{t_p}=0$ and $\partial_r|_{t}=\partial_r|_{t_p}$. In particular, even though the metric is quite different from the Schwarzschild metric, the equation for stationary perturbations in Painlevé coordinates is exactly \cref{eq:scalar_eq}, now valid for all real $r>0$; this happens because the form of the equation depends only on the inverse metric component $g^{rr}$, which is the same for both coordinate systems.

Painlev\'e coordinates also clarify which solution is regular at the horizon. Consider a field with a small frequency, $\Phi\propto e^{-i\omega t}\phi_\omega(r)$. The Frobenius exponents at $r=r_H$ are now $\mp i\omega r_H$, corresponding to ingoing and outgoing waves respectively. Using $a(r)\simeq r_H\ln(r-r_H)$ close to the horizon, up to an additive constant, we find
\begin{equation}
\label{eq:ingoing_outgoing}
    e^{-i\omega t}(r-r_H)^{-i\omega r_H}\simeq e^{-i\omega t_p}\,,\qquad
    e^{-i\omega t}(r-r_H)^{+i\omega r_H}\simeq e^{-i\omega t_p}(r-r_H)^{2i\omega r_H}\,.
\end{equation}
Only the ingoing wave is analytic at the future horizon, so it is the physical solution. As $\omega\to0$ the two exponents merge and both waves reduce to the same analytic static solution. The second static solution arises from their difference,
\begin{equation}
\label{eq:log_from_waves}
    \lim_{\omega\to0}\frac{(r-r_H)^{i\omega r_H}-(r-r_H)^{-i\omega r_H}}{2i\omega r_H}=\ln(r-r_H)\,,
\end{equation}
and it necessarily contains the outgoing wave, therefore the static limit of the physical solution is the one without the logarithm. We emphasize that the divergence of the logarithmic solution is not a coordinate artifact, since $\Phi$ is a scalar and the horizon is a regular region of spacetime.

\subsection{The black hole versus the neutron star}
\label{sec:neutron_star}
The same vacuum equation \cref{eq:scalar_eq} describes the exterior of a spherically symmetric star of radius $R_\star>r_H$, and the equations still separate. Now, the original equation was valid only for $r > r_H$ yet we were able to formally extend it to the entire complex plane. We can do the same here, where the original equation applies only to $r > R_\star$. Why then does the Love number argument not apply? The answer is simple: vacuum Einstein equations hold only for $r>R_\star$. Thus there is no reason to apply a regularity condition at $r = r_H$. To be clear: the actual solution is regular throughout the star, including at the point $r = r_H$. But that solution is to the sourced Einstein equation. On the other hand, there is no justification for insisting that the solutions of the exterior vacuum equations should be regular at $r_H$ if extended to the would-be horizon. 

We drop regularity at the (now fictitious) horizon, and replace it with a condition imposed at $r=R_\star$, which we will not have to discuss in detail. Up to an overall rescaling, which makes no difference in the tidal Love number, the solution will not be $\phi_{\rm regular}$ anymore, but rather
\begin{equation}
    \phi_{\rm star}=\phi_{\rm tidal}+k_\ell^{\rm star}\,\phi_{\rm response} \, ,
\end{equation}
where the tidal Love number of the star $k_\ell^{\rm star}$ will be fixed by the boundary condition at $R_\star$. Crucially, the formal continuation of $\phi_{\rm star}$ to $r<R_\star$ can have a branch point at $r_H$, terminating at the origin. This means that we allow the logarithm terms in \cref{eq:local_solution_origin} and \cref{eq:local_solution_horizon}. 
For the branch cut to end and the monodromies to cancel, the coefficients in \cref{eq:local_solution_origin,eq:local_solution_horizon} must be the related, forcing
\begin{equation}
\label{eq:log_match_resp}
    b_\ell^{0}\,A(r)=-b_\ell^{r_H}\,C(r) \, .
\end{equation}
Compared to $\phi_{\rm regular}$, the solution for the star has a new term
\begin{equation}
\label{eq:double_log}
    \phi_{\rm star} \supset b_\ell^{r_H}\,C(r)\ln\frac{r-r_H}{r} \, ,
\end{equation}
and we see that the expansion at large $r$ of $\phi_\ell$ generically has poles, suggesting that Love numbers are generically non-zero.

\begin{figure}
    \centering
    \includegraphics{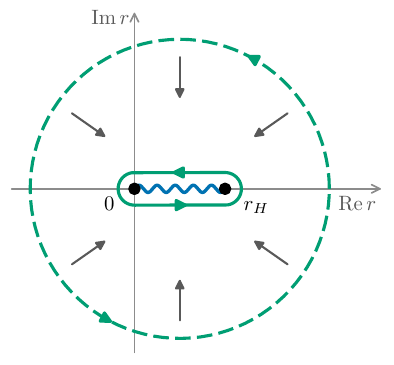}
    \caption{Contour deformation for the Love number of a spherically symmetric star. The contour at infinity (dashed green line) is shrunk, as indicated by the gray arrows, until it wraps the branch cut between $0$ and $r_H$ (solid green line around the wavy blue line). The Love number is the integral of the discontinuity of $r^\ell\phi_\ell$ across the cut.}
    \label{fig:contour_star}
\end{figure}

From the point of view of \cref{eq:Love_integral} the contour at large $r$, when shrinked, now picks up the contribution from the the branch cut, as in \cref{fig:contour_star}, even though they do not extend into the physical region. The value of the integral can be worked out in detail if we consider explicit solutions. In the case of four-dimensional Schwarzschild, the general solutions are Legendre functions, and \cref{eq:double_log} is
\begin{equation}
\label{eq:double_log2}
    b_\ell^{r_H}\,P_\ell\!\left(\frac{2r}{r_H}-1\right)\ln\frac{r-r_H}{r}\,,
\end{equation}
with $b_\ell^{r_H}$ the coefficient in \cref{eq:local_solution_horizon}, which will depend on the details of the compact object we study. We can now compute the Love number from \cref{eq:Love_integral}, with $\phi_\ell$ normalized to $r^\ell$ at large $r$. As shown in \cref{fig:contour_star}, we shrink the contour at infinity until it wraps the cut, where only the discontinuity $-2\pi i\,b_\ell^{r_H} P_\ell$ of $\phi_\ell$ contributes, and
\begin{equation}
\label{eq:tidal_neutron}
    k_\ell=-b_\ell^{r_H}\int_0^{r_H}r^\ell\,P_\ell\!\left(\frac{2r}{r_H}-1\right)\dd r=-\frac{(\ell!)^2}{(2\ell+1)!}\,b_\ell^{r_H}\,r_H^{\ell+1}\,.
\end{equation}
The Love number is thus different from zero whenever the cut is present. Similar integrals of Legendre functions between the origin and the horizon appear in the study of quadratic Love numbers~\cite{Iteanu:2024dvx,Savic:2026ucs}, where they arise from explicit manipulations of the Legendre functions, while here they follow from a contour deformation.
The contour argument for the vanishing of Love numbers requires a regularity condition at a finite singular point of the vacuum equation, and only a horizon provides one.

\section{Extensions}
\label{sec:extensions}

\subsection{Higher dimensions}
\label{sec:higher-dim}
In $D$ spacetime dimensions, the story is somewhat different. It has been shown that the Love numbers vanish only when $\hat\ell\equiv\frac{\ell}{D-3}$ is an integer~\cite{Kol:2011vg,Hui:2020xxx}. Here we will show that this result can be obtained using complex techniques and the Frobenius method.

The metric is
\begin{equation}
    \dd s^2=-f(r)\,\dd t^2+\frac{\dd r^2}{f(r)}+r^2\dd\Omega_{D-2}^2\,,\qquad f(r)=1-\left(\frac{r_H}{r}\right)^{\!D-3}\,,
\end{equation}
and in terms of the variable
\begin{equation}
\label{eq:x-defined}
    x\equiv\left(\frac{r}{r_H}\right)^{\!D-3}
\end{equation}
the static equation becomes
\begin{equation}
\label{eq:higher_d_x}
    \deriv{}{x}\left(x(x-1)\,\deriv{\phi_\ell}{x}\right)=\hat\ell(\hat\ell+1)\,\phi_\ell\,.
\end{equation}
But this is just \cref{eq:scalar_eq} with $r/r_H\to x$ and $\ell\to\hat\ell$. The $D-3$ complex roots of $f(r)=0$ are all mapped to $x=1$, so there are again only three singular points, with Frobenius exponents
\begin{equation}
\label{eq:exponents_higher_d}
    x=0:\ \{0,0\}\,,\qquad x=1:\ \{0,0\}\,,\qquad x=\infty:\ \{\hat\ell+1,\,-\hat\ell\}\quad(\text{in the variable }1/x)\,.
\end{equation}
The only difference with respect to four dimensions is that $\hat\ell$ does not need to be an integer. 

At infinity
\begin{equation}
\label{eq:higher_d_infinity}
    \phi_{\rm response}=x^{-\hat\ell-1}\left[1+\mathcal{O}\left(\frac1x\right)\right]\,,\qquad
    \phi_{\rm tidal}=x^{\hat\ell}\left[1+\mathcal{O}\left(\frac1x\right)\right]-c\,\phi_{\rm response}\ln x\,,
\end{equation}
where the logarithm is possible only if the exponents differ by an integer, i.e. if $2\hat\ell$ is an integer.

As before, there are various cases, depending on whether the difference in exponents is an integer. It turns out that there are three cases of interest.
\begin{enumerate}
\item If $\hat\ell$ is an integer, the argument of \cref{sec:linear} applies without changes: $c=0$, $\phi_{\rm regular}$ is a polynomial in $x$ and $k_\ell=0$.

If $\hat\ell$ is not an integer, the solutions have fractional powers multiplying the analytic parts. Thus, they can have branch points even without logarithms.
Suppose then that we go once around a large circle. Since $\phi_{\rm regular}$ has no branch point at $x=1$, the circle can be shrunk to a small loop around the origin, where \cref{eq:local_solution_origin} shows that $\phi_{\rm regular}$ can only shift by a multiple of $A(x)$. In particular, it cannot be multiplied by a phase different from one. There are thus two sub-cases:
\item If $2\hat\ell$ is not an integer, there is no logarithm at infinity. If $k_\ell$ were zero, $\phi_{\rm regular}=\phi_{\rm tidal}$ would be multiplied by $e^{2\pi i\hat\ell}\neq1$. Therefore $k_\ell\neq0$.
\item If $\hat\ell$ is a half-integer and $c$ were zero, all solutions would change sign, including $\phi_{\rm regular}$. Therefore $c\neq0$, and the Love numbers run.
\end{enumerate}

\subsection{Reissner-Nordstr\"om}
\label{sec:RN}
We now turn to non-extremal charged (Reissner-Nordstr\"om) black holes in $D$ dimensions where
\begin{equation}
\label{eq:RN-D}
    \dd s^2 = - f(r)\, \dd t^2 + \frac{\dd r^2}{f(r)} + r^2 \dd\Omega_{D-2}^2 \, ,\qquad f(r) = 1- \frac{2M}{r^{D-3}} + \frac{Q^2}{r^{2(D-3)}} \, ,
\end{equation}
with $Q<M$. The function $f$ has two zeros, at the event horizon $r_+$ and at the Cauchy horizon $r_-$. For the Schwarzschild black hole the contour argument relied on having only three singular points, namely the origin, the horizon and infinity. One might worry that the Cauchy horizon introduces a fourth one and invalidates the argument. Fortunately, this is not the case.

We again use the variable $x$, now without rescaling it by the horizon radius, $x\equiv r^{D-3}$. 
Then the static equation becomes
\begin{equation}
\label{eq:RN_x}
    \deriv{}{x}\left(x^2f\,\deriv{\phi_\ell}{x}\right)=\hat\ell(\hat\ell+1)\,\phi_\ell \, ,\qquad x^2f=x^2-2Mx+Q^2=(x-x_+)(x-x_-) \, ,
\end{equation}
where $x_\pm=r_\pm^{D-3}=M\pm\sqrt{M^2-Q^2}$. The finite singular points are the zeros of $x^2f$. In the neutral case $x^2f=x(x-2M)$, and the origin was one of them. 
But in the charged case, we see that $x^2f=Q^2\neq0$ at $x=0$. Thus, the origin is now merely an ordinary point of the equation, where all solutions have a Taylor expansion. However, there is now a singular point at $x=x_-$. There are therefore still only three singular points, with Frobenius exponents
\begin{equation}
\label{eq:exponents_RN}
    x=x_-:\ \{0,0\}\,,\qquad x=x_+:\ \{0,0\}\,,\qquad x=\infty:\ \{\hat\ell+1,\,-\hat\ell\}\quad(\text{in the variable }1/x)\,.
\end{equation}
These are the exponents of \cref{eq:exponents_higher_d}, with $x_-$ in place of the origin. In fact, the variable $y\equiv\frac{x-x_-}{x_+-x_-}$ maps the Cauchy horizon to $y=0$ and the event horizon to $y=1$, and it brings \cref{eq:RN_x} exactly to the form of \cref{eq:higher_d_x}. All the results of \cref{sec:higher-dim} then follow: $k_\ell=0$ if $\hat\ell$ is an integer, the Love numbers run if $\hat\ell$ is a half-integer, and they are different from zero and do not run otherwise. In four dimensions $\hat\ell=\ell$, so the static Love numbers of a scalar field on a Reissner-Nordstr\"om black hole vanish for every $\ell$.

\section{Gravity}
\label{sec:gravity}
We now turn to gravitational perturbations of a four-dimensional Schwarzschild black hole. As in \cref{sec:linear}, the problem reduces to a second order equation for a single radial function, with the same three singular points $r=0$, $r_H$ and $\infty$. Rather than repeating the argument of \cref{sec:linear}, we will map the gravitational equations to the scalar one. The maps have polynomial coefficients, so they introduce neither poles nor branch cuts, and they preserve the boundary conditions. It follows that the gravitational tidal fields are polynomials in $r$, just like $\phi_{\rm tidal}$, and that the Love numbers vanish in both the axial and the polar sector,
\begin{equation}
\label{eq:gravity_love}
    k_\ell^{\rm axial}=k_\ell^{\rm polar}=0\qquad\text{for all }\ell\geq2\,,
\end{equation}
in agreement with~\cite{Damour:2009vw,Binnington:2009bb,Kol:2011vg,Hui:2020xxx}.

We consider static perturbations $\delta g_{\mu\nu}$ with $\ell\geq2$, which are the multipoles that can describe a tidal field. By spherical symmetry the radial equations do not depend on $m$, so we set $m=0$ and write $Y_\ell(\theta)$ for the corresponding harmonic. Perturbations split according to their parity into an axial (odd) and a polar (even) sector, which decouple at linear order. We work in Regge-Wheeler gauge, which for $\ell\geq2$ leaves no residual freedom, and we use $\Delta=r(r-r_H)$, so that $f=\Delta/r^2$.

\subsection{Axial sector}
\label{sec:odd}
In Regge-Wheeler gauge the axial perturbation contains two radial functions, $h_0$ and $h_1$,
\begin{equation}
\label{eq:axial_ansatz}
    \delta g_{t\varphi}=h_0(r)\sin\theta\,\partial_\theta Y_\ell\,,\qquad \delta g_{r\varphi}=h_1(r)\sin\theta\,\partial_\theta Y_\ell\,.
\end{equation}
The $r\varphi$ component of the vacuum Einstein equations reads $(\ell-1)(\ell+2)\,h_1=0$, so $h_1$ vanishes and $h_0$ is the only independent variable. The $t\varphi$ component then gives
\begin{equation}
\label{eq:h0_eq}
    h_0''-\frac{\ell(\ell+1)\,r-2r_H}{r^2(r-r_H)}\,h_0=0\,.
\end{equation}
This equation can be mapped to the scalar one. If $\phi_\ell$ solves \cref{eq:scalar_eq}, then
\begin{align}
\label{eq:axial_map}
    h_0&=\Delta\left[(\ell-1)(\ell+2)\,\phi_\ell'-2(r-r_H)\,\phi_\ell''\right]\nonumber\\
    &=(r-r_H)\left[\big((\ell^2+\ell+2)\,r-2r_H\big)\phi_\ell'-2\ell(\ell+1)\,\phi_\ell\right]
\end{align}
solves \cref{eq:h0_eq}, as one can verify by direct substitution. In the second line we used the scalar equation to eliminate $\phi_\ell''$. Together with \cref{eq:spin_raising}, this map is the metric version of the spin ladder of~\cite{Hui:2021vcv}: in both sectors the perturbed Weyl scalar $\Psi_0$ is proportional to $\phi_\ell''$, which solves the static Teukolsky equation with $s=2$.

The map \cref{eq:axial_map} has three properties that allow us to import the results of \cref{sec:linear}. First, its coefficients are polynomials in $r$, so it introduces neither poles nor branch cuts. Second, it is invertible on the space of solutions. Indeed, the determinant of the linear transformation from $(\phi_\ell,\phi_\ell')$ to $(h_0,h_0')$ is $-(\ell-1)\,\ell^2(\ell+1)^2(\ell+2)\,\Delta$, which for $\ell\geq2$ is different from zero away from the singular points. The singularity of the map for $\ell=0,1$ reflects that these modes carry no physical tidal field in the gravitational case. Third, it preserves the boundary conditions. At the horizon, once again the solution with a logarithmic branch point is excluded by regularity.\footnote{Here the solution with the logarithm is finite at $r_H$, where it tends to a non-zero constant, but it is still singular. In terms of the Painlev\'e time of \cref{eq:painleve}, which is well defined at the future horizon, the perturbation is $h_0\,\dd t\,\dd\varphi=h_0\left(\dd t_p-a'(r)\,\dd r\right)\dd\varphi$. Since $a'(r)$ diverges at $r_H$, regularity requires $h_0(r_H)=0$, which is satisfied only by the image of $\phi_{\rm tidal}$.} At large $r$ we have
\begin{equation}
\label{eq:axial_asympt}
    r^\ell\ \to\ \ell^2(\ell-1)\,r^{\ell+1}\,,\qquad r^{-\ell-1}\ \to\ -(\ell+1)^2(\ell+2)\,r^{-\ell}\,,
\end{equation}
so the growing and decaying solutions are mapped into the growing and decaying ones.

We have shown in \cref{sec:linear} that $\phi_{\rm tidal}$ is a polynomial of degree $\ell$. It follows that the axial tidal field is a polynomial of degree $\ell+1$, for example $h_0\propto r^2(r-r_H)$ for $\ell=2$, and there is no response. The image of $\phi_{\rm response}$, on the contrary, has a pole at the origin together with the branch cut between $0$ and $r_H$.

\subsection{Polar sector}
\label{sec:even}
The polar perturbation contains four radial functions,
\begin{equation}
\label{eq:polar_ansatz}
    \delta g_{tt}=f H_0\,Y_\ell\,,\qquad \delta g_{tr}=H_1\,Y_\ell\,,\qquad \delta g_{rr}=\frac{H_2}{f}\,Y_\ell\,,\qquad \delta g_{ab}=r^2K\,\gamma_{ab}\,Y_\ell\,,
\end{equation}
where $\gamma_{ab}$ is the metric of the unit sphere. The $tr$ component of the Einstein equations gives $H_1=0$, and the traceless part of the angular components gives $H_2=H_0$. The remaining equations determine $K$ algebraically in terms of $H_0$ and $H_0'$,
\begin{equation}
\label{eq:K_eq}
    (\ell-1)(\ell+2)\,K=\left[(\ell-1)(\ell+2)+\frac{r_H(2r-r_H)}{\Delta}\right]H_0+r_H\,H_0'\,.
\end{equation}
Thus $H_0$ is the only independent variable, and it obeys
\begin{equation}
\label{eq:H0_RW}
    \left(\Delta\,H_0'\right)'-\left[\ell(\ell+1)+\frac{r_H^2}{\Delta}\right]H_0=0\,,
\end{equation}
which differs from the scalar equation only by the last term in the brackets. The map from the scalar solutions is
\begin{equation}
\label{eq:spin_raising}
    H_0=\Delta\,\phi_\ell''=\ell(\ell+1)\,\phi_\ell-(2r-r_H)\,\phi_\ell'\,,
\end{equation}
and it has the same three properties as in the axial sector. Its coefficients are polynomials, its determinant is $(\ell-1)\ell(\ell+1)(\ell+2)$, and it preserves the boundary conditions. At the horizon the solution with the logarithm now diverges as $1/(r-r_H)$ and is excluded, while at large $r$
\begin{equation}
\label{eq:polar_asympt}
    r^\ell\ \to\ \ell(\ell-1)\,r^\ell\,,\qquad r^{-\ell-1}\ \to\ (\ell+1)(\ell+2)\,r^{-\ell-1}\,.
\end{equation}
Therefore the polar tidal field is a polynomial of degree $\ell$, and again there is no response. For $\ell=2$ it is $H_0\propto r(r-r_H)$, and \cref{eq:K_eq} gives $K\propto r^2-r_H^2/2$.

\section{Sources}
\label{sec:sources}
So far we have considered linear perturbations. In this section we go beyond linear order, focusing on the four-dimensional Schwarzschild black hole. At higher orders in the tidal amplitude the lower orders act as a source for the higher ones, and nonlinear Love numbers can arise in this way~\cite{Riva:2023rcm,Iteanu:2024dvx}. We ask what survives of the contour argument. We have seen that the linear gravitational problem can be mapped onto the scalar wave equation, and we will show below that this is possible also in the presence of a source. We therefore start with a general discussion of the scalar wave equation with a source $S$,
\begin{equation}
\label{eq:L_sigma}
    L\phi_\ell\eqdef\left(\Delta\phi_\ell'\right)'-\ell(\ell+1)\phi_\ell=S(r)\,,\qquad\Delta=r(r-r_H)\,,
\end{equation}
where the left-hand side is that of \cref{eq:general_ODE} multiplied by $\Delta$. At each order in the tidal amplitude $S$ is a known function, built from the lower orders.

Throughout this section we assume that $S$ is a rational function of $r$ whose only possible pole is at the origin and infinity, a condition true for many interactions. In particular $S$ is analytic at $r_H$, so that a solution regular at the horizon exists.

\subsection{Naive extension}
\label{sec:naive}
Let us first see when the contour argument of \cref{sec:residue} extends without modifications. The homogeneous solutions have the properties discussed in \cref{sec:linear}, but the particular solution may not. We therefore make two assumptions:
\begin{enumerate}
    \item[(i)] the solution has no branch cut reaching infinity;
    \item[(ii)] the source has no pole at $r=0$. The particular solution then has no pole there either, and the local behavior of $\phi_\ell$ at the origin is still \cref{eq:local_solution_origin}.
\end{enumerate}
The conclusion is then immediate. The solution regular at the horizon cannot have a logarithmic branch cut starting at $r=0$, as this cut would have to end at the horizon or at infinity, and we have excluded both. The solution regular at the horizon is therefore analytic in the whole finite plane, the Love number vanishes $k_\ell=0$ and in fact the solution is a polynomial, by the same arguments of the linear case without using the explicit form of the source.

A concrete example in which both assumptions hold is provided by the quadratic gravitational perturbations of Schwarzschild, sourced by polar tides. At second order in the tidal amplitude $H_0$ obeys \cref{eq:H0_RW} with a source $S_{\rm GR}$ quadratic in the linear tidal fields,
\begin{equation}
\label{eq:H0_sourced}
    \left(\Delta H_0'\right)'-\left[\ell(\ell+1)+\frac{r_H^2}{\Delta}\right]H_0=S_{\rm GR}\,.
\end{equation}
The map $H_0=\Delta\,\partial_r^2\phi_\ell$ of \cref{eq:spin_raising} works also in this case, and it brings us back to \cref{eq:L_sigma} with a source $S$ given by
\begin{equation}
\label{eq:GR_map}
    \Delta\,\partial_r^2S=S_{\rm GR}\,.
\end{equation}
Assumption (i) requires some work, and it was checked in~\cite{Iteanu:2024dvx,Savic:2026ucs} for all multipoles. Assumption (ii) is true by inspection: $S_{\rm GR}$ is $\Delta$ times a polynomial in $r$, so that $S$ is a polynomial, and the quadratic Love numbers then vanish by the argument above.
For example, the tide $H_0=r(r-r_H)\,P_2(\cos\theta)$ sources the $\ell=2$ component at second order with
\begin{equation}
\label{eq:source_example}
    S_{\rm GR}=-\frac{\Delta}{14}\left(28r^2+2r_H\,r-9r_H^2\right)\,,\qquad S=-\frac{r^4}{6}-\frac{r_H\,r^3}{42}+\frac{9\,r_H^2\,r^2}{28}\,,
\end{equation}
up to terms linear in $r$ in $S$, which drop out of \cref{eq:GR_map}.

In the rest of this section we discuss what happens when the assumptions (i) or (ii) fail. In \cref{sec:log_condition} we derive the condition on the source under which there is no logarithm at infinity, and discuss a realistic example where it fails. In \cref{sec:laurent} we allow for a source which is singular at $r=0$: the contour integral then receives a contribution from the origin.

\subsection{Allowing a logarithm at infinity}
\label{sec:log_condition}
At cubic order in the tidal amplitude, non-axisymmetric tides induce nonzero Love numbers in general relativity~\cite{Bucciotti:2026ydb,Zhang:2026uuv,Parra-Martinez:2026uul}. This happens because assumption (i) fails: the source generates a logarithm at infinity, although it has no pole at the origin.

The coefficient of the logarithm is still computed by the formula in~\cite{Riva:2023rcm,Iteanu:2024dvx}. We now recover it with our methods. The solution of \cref{eq:L_sigma} can be written with the method of variation of constants as
\begin{equation}
\label{eq:variation}
    \phi_\ell=\frac{1}{2\ell+1}\left[\phi_{\rm tidal}\int^r\phi_{\rm response}\,S\,\dd r'-\phi_{\rm response}\int^r\phi_{\rm tidal}\,S\,\dd r'\right]\,,
\end{equation}
where $\phi_{\rm tidal}$ and $\phi_{\rm response}$ are the homogeneous solutions defined in \cref{eq:nolog_infinity}, whose Wronskian is $\phi_{\rm tidal}\,\phi_{\rm response}'-\phi_{\rm tidal}'\,\phi_{\rm response}=-\frac{2\ell+1}{\Delta}$.

Under assumption (ii) $\phi_{\rm tidal}\,S$ is a polynomial, so a logarithm at large $r$ can only come from a $1/r$ term in $\phi_{\rm response}\,S$,
\begin{equation}
\label{eq:phi_structure}
    \phi_\ell\supset c_{\rm log}^{\rm tidal}\,\phi_{\rm tidal}\ln r\,,
\end{equation}
whose coefficient we extract with a contour integral along a large circle,
\begin{equation}
\label{eq:c_residues}
    c_{\rm log}^{\rm tidal}=\frac{1}{2\ell+1}\,\frac{1}{2\pi i}\oint_{|r|=R}\phi_{\rm response}\,S\,\dd r\,.
\end{equation}
The only singularity of the integrand at finite $r$ is the branch cut of $\phi_{\rm response}$ between $0$ and $r_H$, so we can shrink the contour onto that cut. There the discontinuity of $\phi_{\rm response}$ is regular at both ends, so it is proportional to $\phi_{\rm regular}$, which coincides with $\phi_{\rm tidal}$. We write it as $2\pi i\,\kappa\,\phi_{\rm tidal}$, where $\kappa$ is a nonzero constant, and find
\begin{equation}
\label{eq:no_log_condition}
    c_{\rm log}^{\rm tidal}=\frac{\kappa}{2\ell+1}\int_0^{r_H}\phi_{\rm tidal}\,S\,\dd r\,,
\end{equation}
and there is no logarithm if and only if the integral on the right-hand side vanishes, which is the condition of~\cite{Riva:2023rcm,Iteanu:2024dvx}. In general relativity this condition fails at cubic order~\cite{Bucciotti:2026ydb}. When the logarithm is present, the Love number, defined by analytic continuation in $\ell$, is also different from zero. In \cref{app:love_from_log} we show that
\begin{equation}
\label{eq:k_from_log}
    k_\ell=\frac{c_{\rm log}^{\rm tidal}}{2\kappa}=\frac{1}{2(2\ell+1)}\int_0^{r_H}\phi_{\rm tidal}\,S\,\dd r\,.
\end{equation}

\subsection{Singularity at the origin}
\label{sec:laurent}
We now relax assumption (ii), as interactions with more than two derivatives can generate a pole at $r=0$ in the source. This is the case, for example, for the higher curvature corrections expected in an effective theory of gravity. As an example, we consider a test scalar field $\Phi$ coupled to $\text{Riemann}^3$ through the interaction $-\frac\lambda2\,R_{\mu\nu}{}^{\rho\sigma}R_{\rho\sigma}{}^{\alpha\beta}R_{\alpha\beta}{}^{\mu\nu}\,\Phi^2$. On Schwarzschild $R_{\mu\nu}{}^{\rho\sigma}R_{\rho\sigma}{}^{\alpha\beta}R_{\alpha\beta}{}^{\mu\nu}=12\,r_H^3/r^9$, and the equation of motion is
\begin{equation}
\label{eq:riem3}
    \Box\Phi=g\,\frac{r_H^{7}}{r^{9}}\,\Phi\,,\qquad g\eqdef\frac{12\,\lambda}{r_H^{4}}\,.
\end{equation}
Expanding in the coupling $g$, $\phi_\ell=\phi_{\rm tidal}+g\,\phi^{(1)}_\ell+\dots$, the first correction obeys
\begin{equation}
\label{eq:riem3_first}
    L\phi^{(1)}_\ell=\left(\frac{r_H}{r}\right)^{7}\phi_{\rm tidal}\,,
\end{equation}
where $L$ was defined in \cref{eq:L_sigma}, and the source has a pole at the origin, where $\phi_{\rm tidal}(0)\neq0$. The particular solution close to $r=0$ is then
\begin{equation}
\label{eq:riem3_local}
    \phi^{(1)}_\ell\simeq-\frac{\phi_{\rm tidal}(0)}{36}\left(\frac{r_H}{r}\right)^{6}.
\end{equation}
The local behavior at the origin is thus different from that of the homogeneous solutions, and the solution has a pole.

\paragraph{Logarithms at infinity.}
Is there also a logarithm at infinity? As in \cref{sec:log_condition}, we look for a $1/r$ term in the two integrands of \cref{eq:variation}. The first one, $\phi_{\rm response}\,S$, decays as $r^{-8}$ for every $\ell$ and never contains it. The second one, $\phi_{\rm tidal}\,S$, is proportional to $r^{-7}\phi_{\rm tidal}^2$, where $\phi_{\rm tidal}^2$ is a polynomial of degree $2\ell$. A $1/r$ term requires a power $r^6$ in this polynomial, i.e. $\ell\geq3$. Then
\begin{equation}
\label{eq:riem3_clog}
    c_{\rm log}^{\rm tidal}=0\,,\qquad
    c_{\rm log}^{\rm response}=
    \begin{cases}
        0 & \ell\leq2\,,\\[1mm]
        -\dfrac{1}{2\ell+1}\,\Res\limits_{r=0}\left(\phi_{\rm tidal}\,S\right)\neq0 & \ell\geq3\,.
    \end{cases}
\end{equation}
The conclusion is that Love numbers do not run for $\ell\leq2$, while they run for $\ell\geq3$. We discuss the two cases in turn.

\paragraph{Finite Love numbers, \texorpdfstring{$\boldsymbol{\ell\leq2}$}{l <= 2}.}
There is no branch cut, so we can shrink the contour of \cref{eq:Love_integral} as we did in \cref{sec:residue}. The contour now encloses the pole at the origin, and instead of zero we find its residue,
\begin{equation}
\label{eq:tail_from_pole}
    k_\ell=\frac{1}{2\pi i}\oint_{|r|=R}r^\ell\,\phi_\ell\,\dd r=g\,\Res_{r=0}\left(r^\ell\phi^{(1)}_\ell\right)\neq0\,.
\end{equation}
For example, $k_2=-\frac{113}{5400}\,g\,r_H^5$. This is a genuine response, because the corrections to the tidal field start at $r^{\ell-7}$, which decays faster than $r^{-\ell-1}$ for $\ell\leq2$.

\paragraph{Running Love numbers, \texorpdfstring{$\boldsymbol{\ell\geq3}$}{l >= 3}.}
The solution regular at the horizon now contains the term $c_{\rm log}^{\rm response}\,\phi_{\rm response}\ln r$, so it has a branch cut between the origin and infinity, which we place along the negative real axis. The coefficient of $\phi_{\rm response}$ in this solution is
\begin{equation}
\label{eq:riem3_mu}
    c_{\rm log}^{\rm response}\,\ln\frac r\mu+k_\ell(\mu)\,,
\end{equation}
where we made explicit the arbitrary scale $\mu$ that enters the logarithm. Its arbitrariness is compensated by a corresponding dependence of $k_\ell$ on $\mu$, the same renormalization group idea that is ubiquitous in quantum field theory. Only the entire combination is independent of $\mu$: a change of scale moves a constant from one term to the other, which is the statement that Love numbers run.

\begin{figure}
    \centering
    \includegraphics{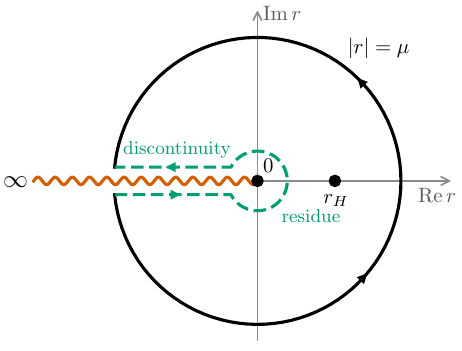}
    \caption{The contour that computes the running Love number $k_\ell(\mu)$ of a scalar field coupled to $\text{Riemann}^3$ as in \cref{eq:riem3}, for $\ell\geq3$ (see \cref{sec:laurent}). The wavy orange line is the branch cut between the origin and infinity. The circle of radius $\mu$ (solid black line), open at the cut, can be deformed into the dashed green path. This path collects the residue at the origin and the discontinuity across the portion of the cut inside the circle, which grows with $\mu$. The horizon $r_H$ does not contribute, because the solution is regular there.}
    \label{fig:running_contour}
\end{figure}

The Love number is still given by a contour integral, if we take the big circle at $R=\mu\gg r_H$, where the logarithm in \cref{eq:riem3_mu} does not contribute. The circle is open at the cut, as shown in \cref{fig:running_contour}, so it cannot be shrunk freely. We can deform it into a path that follows the two sides of the cut and goes around the origin. By the same argument that led to \cref{eq:nolog_match}, the discontinuity across the cut is $2\pi i\,c_{\rm log}^{\rm response}\,\phi_{\rm response}$, and we find
\begin{equation}
\label{eq:riem3_k_mu}
    k_\ell(\mu)=\frac{1}{2\pi i}\int_{|r|=\mu}r^\ell\,\phi_\ell\,\dd r
    =g\,\Res_{r=0}\left(r^\ell\phi^{(1)}_\ell\right)-c_{\rm log}^{\rm response}\int_{-\mu}^{0}r^\ell\,\phi_{\rm response}\,\dd r\,.
\end{equation}
The first term is the same as for $\ell\leq2$, while the second one comes from the cut. At large $r$ the integrand $r^\ell\phi_{\rm response}$ reduces to $1/r$, so the second term grows as $c_{\rm log}^{\rm response}\ln\mu$: the Love number runs because a larger circle wraps a longer portion of the cut.

The same threshold in $\ell$ was found in~\cite{Katagiri:2023umb} for power law corrections to the potential, and in~\cite{Charalambous:2022rre} for a scalar field minimally coupled to $\text{Riemann}^3$ gravity. More generally, the analytic structure of the solution tells us which Love numbers can run, independently of the details of the interaction: singularities at finite $r$ contribute a constant, while running requires a branch cut that reaches infinity.

\section{Conclusions}
\label{sec:conclusions}
In this work we have studied the static tidal response of black holes from the analytic structure of the perturbations in the complex plane of the radial coordinate. The Love number is the residue at infinity of the solution regular at the horizon, and it vanishes whenever the solution is entire, which happens when there is no branch cut reaching infinity. 

At linear order we have shown that the absence of such a cut follows from the integrality of the Frobenius exponents at the three singular points with no need to inspect the solutions. 
We have also seen that the argument distinguishes a black hole from a star through the regularity condition at a finite singular point of the vacuum equation.
At nonlinear order the vanishing of the Love numbers follows from the assumption that the sources generate no logarithm, and no pole at the origin.

One of the main advantages of our method is its economy: we  never needed to match a near zone solution to a far zone one. This could be useful in situations where the mode solutions are not known \cite{Sharma_2024}, such as for the black hole solutions of other theories of gravity. 

While our approach adds to the literature on derivations of the vanishing of black hole Love numbers in various spacetime dimensions, it remains a mathematical derivation. It would certainly be welcome to have a more intuitive, heuristic explanation of the vanishing of tidal Love numbers, originating in the unique physics of black holes.

\section*{Acknowledgments}
We would like to thank Lam Hui, Luca Santoni, and Sudipta Sarkar for helpful discussions.
The authors are supported in part by the Heising-Simons Foundation `Observational Signatures of Quantum Gravity' collaboration grant 2024-5305.

\appendix
\crefalias{section}{appendix}

\section{The Frobenius Method}
\label{app:frobenius}
We review here the salient features of the method of Frobenius, a technique for finding series solutions of ordinary linear differential equations of the form
\begin{equation}
\label{eq:frobenius_type}
    \phi'' + p(r) \phi' + q(r) \phi = 0
\end{equation}
where the functions $p$ and $q$ are singular (diverge) at certain points, $r_\star$. Let $z$ be a local coordinate vanishing at a singular point, i.e. $z=r-r_\star$ for a finite point $r_\star$ and $z=1/r$ for infinity, and let $p$ and $q$ now be the coefficients of the equation once it is written in the variable $z$. The point $z=0$ is a regular singular point if $z\,p$ and $z^2q$ are analytic there. The method of Frobenius then looks for solutions of the form $z^s$ times a power series in $z$. The leading term in the series fixes the exponent $s$ through the so-called indicial equation:
\begin{equation}
\label{eq:indicial}
    s(s-1)+p_0\,s+q_0=0\,,\qquad p_0=\lim_{z\to0}z\,p(z)\,,\qquad q_0=\lim_{z\to0}z^2q(z)\,.
\end{equation}
We call the two roots $s_1$ and $s_2$, with $\mathrm{Re}\,s_1\geq\mathrm{Re}\,s_2$. We will use the following mathematical properties of the two independent local solutions $\phi_1$ and $\phi_2$.
\begin{enumerate}
    \item\label{prop:larger} The larger exponent always gives a solution without logarithms,
    \begin{equation}
    \label{eq:frob_1}
        \phi_1=z^{s_1}\sum_{n=0}^\infty a_n z^n \, .
    \end{equation}
    \item\label{prop:nonint} If $s_1-s_2$ is not an integer, the second solution has the same form, $\phi_2=z^{s_2}\sum_{n=0}^\infty b_nz^n$.
    \item\label{prop:int} If $s_1-s_2$ is a positive integer, the second solution can contain a logarithm,
    \begin{equation}
    \label{eq:frob_2}
        \phi_2=z^{s_2}\sum_{n=0}^\infty b_nz^n+C\,\phi_1\ln z \, .
    \end{equation}
    The constant $C$ is fixed by the equation, and it may vanish. The coefficient $b_{s_1-s_2}$ is  free, since we can always add to $\phi_2$ a multiple of $\phi_1$. Importantly, $\phi_1$ is subdominant compared to $\phi_2$ as $z\to0$, so intuitively we can think of the logarithmic term as a sort of ``ambiguity'' in the subleading part of the solution: changing the units of $z$ inside the logarithm, $\ln z\to\ln(\lambda z)$, shifts $\phi_1$ by $C\ln\lambda$.
    \item\label{prop:equal} If $s_1=s_2$, the logarithm is always present in the second solution.
    \item\label{prop:monodromy} The power series converge up to the closest other singular point. Therefore, when the exponents are integers, a solution is single valued around $z=0$ if and only if it has no logarithm. If it has one, going once around $z=0$ shifts $\ln z$ by $2\pi i$, so the values of $\phi_2$ on the two sides of the branch cut differ by a multiple of $\phi_1$,
    \begin{equation}
    \label{eq:frob_monodromy}
        \Disc\phi_2=2\pi i\,C\,\phi_1 \, ,
    \end{equation}
    where $C$ is the coefficient of the logarithm in \cref{eq:frob_2}.
    \item\label{prop:cut} Solutions are analytic away from the singular points, and a branch cut starting at a singular point can only end at another one.
\end{enumerate}

\section{The Love number from the logarithm}
\label{app:love_from_log}
In this appendix we derive \cref{eq:k_from_log}, i.e. the Love number in the presence of a source that generates a logarithm at infinity. We denote by $k_\ell^{(0)}$ the coefficient appearing in \cref{eq:phi_regular}, which is the Love number of the linear problem, while $k_\ell$ is the Love number in the presence of the source. For integer $\ell$ we have shown in \cref{sec:linear} that $k_\ell^{(0)}=0$, so $\phi_{\rm regular}$ and $\phi_{\rm tidal}$ coincide.

The constant $\kappa$ of \cref{eq:no_log_condition} is different from zero because of \cref{eq:log_match_resp}. It is fixed by the same kind of integral as in \cref{eq:c_residues}, replacing $S$ with $r^\ell$. With the normalization in \cref{eq:nolog_infinity}, the integral $\frac{1}{2\pi i}\oint r^\ell\phi_{\rm response}\,\dd r$ equals $1$ on the circle at infinity, and on the cut it equals $\kappa \, \int_0^{r_H}r^\ell\phi_{\rm tidal}\,\dd r$. To connect with existing literature, we did the integral using the explicit expression of $\phi_{\rm tidal}$, obtaining $\kappa=\frac{2\ell+1}{r_H^{2\ell+1}}\left[\frac{(2\ell)!}{(\ell!)^2}\right]^2$.

At integer $\ell$ the response cannot be told apart from the subleading corrections to the tidal field, so we keep the source fixed and continue $\ell$ to $\ell+\delta$, with $|\delta|\ll1$, similarly to what we would do in dimensional regularization. Now $\phi_{\rm tidal}$ contains only the powers $r^{\ell+\delta-m}$, while $\phi_{\rm response}$ has $r^{-\ell-1-\delta-m}$, with no overlap for any integer $m$ and no logarithms (\cref{prop:nonint}). The linear Love number $k^{(0)}_{\ell+\delta}$ does not need to vanish anymore, so $\phi_{\rm regular}$ in \cref{eq:phi_regular} is different from $\phi_{\rm tidal}$.

Let us look for a particular solution. Under assumption (ii) of \cref{sec:naive} the source is a polynomial, and it contains only integer powers of $r$ because we have not continued it. On these powers the operator of \cref{eq:L_sigma} acts as
\begin{equation}
\label{eq:L_on_powers}
    L\,r^m=\left[m(m+1)-(\ell+\delta)(\ell+\delta+1)\right]r^m-m^2\,r_H\,r^{m-1}\,.
\end{equation}
For $\delta\neq0$ the square bracket never vanishes, so we can solve for the coefficients one by one, starting from the highest power of the source and ending at $r^0$. The particular solution is therefore a polynomial and it contains no response. For $m=\ell$ the square bracket is $-(2\ell+1)\,\delta$ at leading order, and we have to divide by it: the coefficient of the integer power $r^\ell$ thus has a pole at $\delta=0$ whenever a logarithm at infinity is present. The full solution must be finite in this limit, so the pole must be canceled by a counterterm in the form of the homogeneous solution regular at the horizon, i.e. $\phi_{\rm regular}$ and not $\phi_{\rm tidal}$. Contrary to the source, the homogeneous solution knows about the continued multipole, and it grows as $r^{\ell+\delta}$ instead of $r^\ell$. At $\delta=0$ the pole cancels and a logarithm is left,
\begin{equation}
\label{eq:log_from_pole}
    \frac{c_{\rm log}^{\rm tidal}}{\delta}\left(r^{\ell+\delta}-r^\ell\right)\;\longrightarrow\;c_{\rm log}^{\rm tidal}\,r^\ell\ln r\,,
\end{equation}
where we fixed the overall coefficient by matching the right hand side with \cref{eq:phi_structure}. The full solution is therefore a polynomial plus $\frac{c_{\rm log}^{\rm tidal}}{\delta}\,\phi_{\rm regular}$, and all the response is contained in the second term, through $k^{(0)}_{\ell+\delta}\,\phi_{\rm response}$. The argument of \cref{sec:residue} still tells us that $k^{(0)}_{\ell+\delta}$ vanishes for $\delta\to0$. However, it is now multiplied by a pole, and the ratio is finite,
\begin{equation}
\label{eq:k_limit}
    k_\ell=c_{\rm log}^{\rm tidal}\,\lim_{\delta\to0}\frac{k^{(0)}_{\ell+\delta}}{\delta}\,.
\end{equation}

To compute this limit, we match the discontinuity of $\phi_{\rm regular}$ at the two ends of the cut between $0$ and infinity, as we did in \cref{eq:nolog_match}. Going once around a large circle multiplies $\phi_{\rm tidal}$ by $e^{2\pi i\delta}$ and $\phi_{\rm response}$ by $e^{-2\pi i\delta}$, so to leading order in $\delta$ for each of the two solutions
\begin{equation}
\label{eq:delta_match}
    \Disc\phi_{\rm regular}(r)=2\pi i\,\delta\left(\phi_{\rm tidal}-k^{(0)}_{\ell+\delta}\,\phi_{\rm response}\right)=2\pi i\left(b_\ell^{0,\rm tidal}+k^{(0)}_{\ell+\delta}\,b_\ell^{0,\rm response}\right)A(r) \, .
\end{equation}
The right-hand side has no logarithm at the origin, so the logarithms must cancel also in the first bracket, which requires $b_\ell^{0,\rm tidal}=k^{(0)}_{\ell+\delta}\,b_\ell^{0,\rm response}$. The last bracket is then $2k^{(0)}_{\ell+\delta}\,b_\ell^{0,\rm response}$. Moreover, at $\delta=0$ the discontinuity of $\phi_{\rm response}$ computed close to the origin tells us that $b_\ell^{0,\rm response}A(r)=\kappa\,\phi_{\rm tidal}(r)$, with the same $\kappa$ of \cref{eq:no_log_condition}. Comparing the two sides of \cref{eq:delta_match} we find
\begin{equation}
\label{eq:k_delta}
    k^{(0)}_{\ell+\delta}=\frac{\delta}{2\kappa}+\mathcal{O}(\delta^2) \, .
\end{equation}
Inserting this in \cref{eq:k_limit} we obtain \cref{eq:k_from_log}, where the factor $\kappa$ cancels with the one in \cref{eq:no_log_condition}.

\bibliographystyle{utphys}
\bibliography{biblio}

\end{document}